\RequirePackage{fix-cm}
\documentclass[cameraready]{Interspeech27}

\usepackage{microtype}
\usepackage{array,tabularx}
\definecolor{cbasefill}{HTML}{B8C2F8}
\definecolor{cbasestroke}{HTML}{4A56B8}
\definecolor{coursfill}{HTML}{F7B6AE}
\definecolor{coursstroke}{HTML}{C94A4A}
\definecolor{ceagerfill}{HTML}{F9DCAA}
\definecolor{ceagerstroke}{HTML}{C27A22}
\definecolor{csoftfill}{HTML}{FAD5D0}
\definecolor{chi}{HTML}{B83232}

\title{Prefix-Conditioned Acoustic Shortlist Reranking for Speculative ASR}

\author[affiliation={1}, equalcontribution]{Yifan}{Li}
\author[affiliation={2}, equalcontribution]{Qiang}{Li}
\author[affiliation={1}]{Jianguo}{Wei}
\author[affiliation={1}]{Wenhuan}{Lu}
\author[affiliation={1}, correspondingauthor]{Xianghu}{Yue}
\address{
    $^1$ Tianjin University, China\\
    $^2$ Banma Network Technology Co., Ltd., China
}
\email{}


\begin{document}

\maketitle

\begin{abstract}
In prefix-conditioned CTC (CTC-Cond) speculative ASR, right after a target correction, base CTC-Cond's next-round position-1 hit rate drops below 60\%, discarding entire blocks. We pair rolling CTC-Cond dynamic top-64 acoustic shortlists with a 3.32M-param token-history reranker in CUDA Graphs. On TEST\_MEETING 2k, paired audits show our reranker lifts post-correction position-1 accuracy by +16.5 to +20.1 pp (>90\% of net fixes), and position-1-only reranking retains 92.2\% of net time savings. On adapted AliMeeting/ASCEND, reranking gains +0.28 pp (0.969x) with confidence/position features alone (C=0), vs. +6.86/+7.44 pp (1.064x/1.076x) for C=1/4. On held-out test sets (B=8), same-checkpoint ON vs. OFF gives 1.092x (+0.004 pp CER; DEV+test 1.086x, 3.698x vs. AR) on WenetSpeech and 1.082x (-0.18 pp MER; DEV+test 1.081x, 2.695x vs. AR) on AliMeeting/ASCEND, with no consistent speedup on English BPE (0.973x--1.010x).
\end{abstract}

\section{Introduction}
Attention encoder--decoder (AED) models such as Whisper~\cite{chan2016las,radford2023whisper} achieve strong ASR accuracy, yet autoregressive (AR) decoding creates a sequential bottleneck. \textbf{Speculative decoding}~\cite{leviathan2023fast,chen2023sampling} and semi-AR extensions like \textbf{DSpark}~\cite{cheng2026dspark} and \textbf{DFlash}~\cite{chen2026dflash} accelerate inference by drafting multi-token blocks for parallel target verification.

Selecting the \textbf{draft model} is central~\cite{cai2024medusa,li2024eagle}. Recent ASR drafters attach neural cross-attention or feature-extrapolation layers to Whisper (\textbf{Whisper-Flash}~\cite{zhou2026whisperflash}, \textbf{EAGLE-ASR}~\cite{zhang2026eagleasr}) or propagate explicit audio-anchor/progress states across horizons (\textbf{AnchorDraft}~\cite{wang2026anchordraft}, \textbf{ProgDraft}~\cite{jia2026progdraft} on Qwen3-ASR). An orthogonal, lighter paradigm in hybrid CTC--attention ASR~\cite{watanabe2017hybrid,hori2017joint} reuses the encoder's linear \textbf{CTC head}~\cite{graves2006ctc} without extra attention layers. Because raw CTC posteriors lack prefix conditioning after a target correction, \textbf{prefix-conditioned CTC (CTC-Cond)}~\cite{hori2017joint,wen2024ctcdrafter} marginalizes CTC paths into next-token proposals without AR fallback, whereas self-speculative CTC-ASR~\cite{saon2026self} uses entropy gating/AR resumption, Mask-CTC/SASD~\cite{higuchi2020maskctc,wu2026sasd} revise low-confidence tokens, and Token Map Drafting~\cite{ho2025tokenmap} uses static text $N$-gram tables. Yet raising CTC draft acceptance without accuracy loss remains open~\cite{saon2026self}: we find base CTC-Cond drops to $55\%$--$60\%$ position-1 accuracy right after a target correction, discarding entire blocks.

Recent LLM drafters combine low-rank transition heads with weighted $L_1$ matching (\textbf{DSpark}~\cite{cheng2026dspark}) and shortlist-restricted serial correction (\textbf{DSpruce}~\cite{nagao2026dspruce}), yet DSpruce corrects \emph{static} per-position text shortlists. \textbf{We study shortlist-restricted token-history reranking inside dynamic CTC-Cond:} CTC-Cond updates the acoustic top-64 shortlist from forward states at every draft step, while a $3.32\text{M}$-param ($0.21\%$ of Whisper large-v3) $C$-token reranker runs inside CUDA Graphs under KV-cached greedy verification. Our contributions are:
\begin{enumerate}[leftmargin=*,itemsep=0.5pt,topsep=1.5pt]
\item \textbf{Dynamic acoustic-shortlist reranking \& mechanism}: Pairing rolling CTC-Cond ($K=64$) with \textsc{FastNgramMarkovAdapter} ($C\in\{1,4\}, r=32$). Same-checkpoint controls ($C=0$: $+0.28$ pp vs.\ $C=1/4$: $+6.86/+7.44$ pp) and paired audits show gains concentrate in post-correction pos-1 rescue ($+16.5$--$+20.1$ pp), while dynamic updates beat precomputed shortlists ($68.78\%$ vs.\ $63.61\%$).
\item \textbf{CUDA-Graph shortlist execution \& shared KV verification}: Capturing shortlist-only selection in CUDA Graphs ($113.0\,\mu\text{s}$/call, $3.00\times$ kernel; $+1.8\%$--$+2.3\%$ end-to-end; $0/64{,}741$ full-$V$ mismatch) under a shared masked KV-cache verifier ($1.307\times$ end-to-end; $317/317$ FP32 parity on diverged TEST\_MEETING utts).
\item \textbf{Same-checkpoint \& held-out evaluation}: Over 25 runs ($B=8$, B200), enabling the adapter achieves \textbf{1.092$\pm$0.002$\times$} on WenetSpeech TEST-only ($+0.004$ pp CER; DEV+test \textbf{1.086$\times$}, \textbf{1.089$\times$} vs.\ S1, full system \textbf{3.698$\times$} vs.\ AR) and \textbf{1.082$\pm$0.002$\times$} on adapted AliMeeting/ASCEND TEST-only ($-0.18$ pp MER; DEV+test \textbf{1.081$\times$}, \textbf{1.070$\times$} vs.\ S1, \textbf{2.695$\times$} vs.\ AR).
\end{enumerate}

\section{Proposed Fusion Architecture}
\begin{figure*}[t]
\centering
\includegraphics[width=0.96\textwidth]{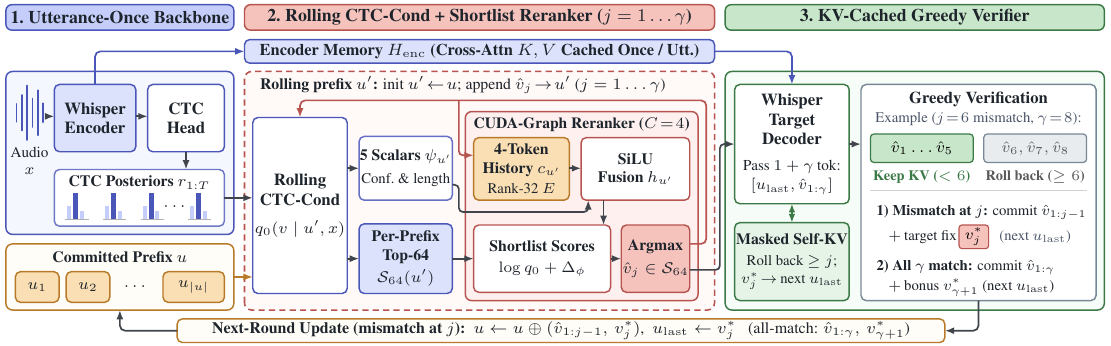}
\vspace{-4pt}
\caption{Prefix-conditioned CTC acoustic-shortlist reranking pipeline (building on~\cite{cheng2026dspark,saon2026self,nagao2026dspruce}). Per round ($\gamma=8$), CTC-Cond updates the per-prefix top-64 shortlist $\mathcal{S}_{64}(u')$ for CUDA-Graph $4$-token reranking, verified in one incremental pass on $[u_{\rm last}, \hat{v}_{1:\gamma}]$ with masked self-KV rollback at positions $\ge j$ (\S2.1--\S2.3).}
\label{fig:arch}
\vspace{-4pt}
\end{figure*}

Figure~\ref{fig:arch} shows our pipeline, decoupling CTC-Cond acoustic pruning, token-history reranking, and KV-cached greedy verification.

\subsection{Parallel Acoustic Backbone: CTC-Cond}
Following~\cite{hori2017joint,saon2026self,wen2024ctcdrafter}, the shared Whisper encoder runs once in parallel to produce framewise CTC~\cite{graves2006ctc} posteriors $r_t(a)$ over vocabulary $\mathcal A$ and blank $\epsilon$, while the attention target defines $p_\theta(v\mid u,x)$ at committed prefix $u$. Let $a_t(u)$ and $b_t(u)$ be CTC forward masses for paths collapsing to $u$ ending in $u_{|u|}$ or $\epsilon$ ($a_t(\varnothing)=0$, $b_t(\varnothing)=\prod_{s\le t}r_s(\epsilon)$, $a_0(u)=0$, $b_0(u)=\mathbf{1}\{u=\varnothing\}$, $\mathbf{1}\{v\ne u_{|u|}\}=1$ for $|u|=0$). The mass entering a first extension by $v$ at frame $t$ is $M_{u,t}(v)=b_{t-1}(u)+\mathbf 1\{v\ne u_{|u|}\}a_{t-1}(u)$, giving extension and stopping masses $F_u(v)=\sum_{t=1}^{T}M_{u,t}(v)r_t(v)$ and $E_u=a_T(u)+b_T(u)$. Normalizing yields the base acoustic proposal
\begin{equation}
G(u)=E_u+\sum_{v\in\mathcal A_{\rm leg}}F_u(v),\quad
q_0(v\mid u,x)=\frac{F_u(v)}{G(u)},
\label{eq:baseproposal}
\end{equation}
where $\mathcal A_{\rm leg}=\{v\in\mathcal A:v<\mathtt{eos}\}$ excludes $\mathtt{eos}$ and illegal Whisper control tokens ($>\mathtt{eos}$) prior to normalization, while $\mathtt{eos}$ receives stopping mass $q_0(\mathtt{eos}\mid u,x)=E_u/G(u)$ after Whisper's 4-token prompt. All marginalization runs in FP32; unreachable prefixes ($G(u)=0$) are masked via $\mathbf 1_{\rm fin}(k)$ during training and fall back to $\mathtt{eos}$ at inference. Separately, we validated the recurrence against exhaustive path enumeration on 1,944 short-prefix cases. Empirically, full-block acceptance under $q_0$ drops as $\gamma$ grows (\S4).

\subsection{\texorpdfstring{$N$}{N}-Gram Markov Sequential Adapter on an Acoustic Shortlist}
To inject sequential dependencies~\cite{cheng2026dspark,nagao2026dspruce} at $O(1)$ shortlist cost~\cite{cheng2026engram,fu2024lookahead}, \textsc{FastNgramMarkovAdapter} extracts the top-$K$ acoustic shortlist $\mathcal S_K(u)=\{v_1,\dots,v_K\}$ ($K=64$, covering $96.2\%$--$96.5\%$ of target top-1 tokens during WenetSpeech training) from the rolling CTC-Cond proposal $q_0(\cdot\mid u,x)$ at each draft step. Unlike DSpruce's static text-block shortlist~\cite{nagao2026dspruce}, $\mathcal S_K(u)$ is recomputed from CTC forward states after every drafted token and target correction. It is a low-rank neural shortlist reranker conditioned on the $C$ latest tokens $c_u=(u_{|u|},\dots,u_{|u|-C+1})$ ($C=1$ for $2$-gram, default $C=4$ for $5$-gram transition; padded with blank for indices $\le 0$) via rank-$r$ embeddings $E\in\mathbb R^{V\times r}$ ($e_j=E[c_{u,j}]$, $r=32$):
\begin{equation}
\begin{aligned}
h_{\rm ctx}&=e_0+\operatorname{SiLU}(W_{\rm ctx}[e_0;\dots;e_{C-1}]+b_{\rm ctx}),\\
h_u&=h_{\rm ctx}+W_\psi\psi_u+b_\psi,
\end{aligned}
\label{eq:ngram_ctx}
\end{equation}
where $\psi_u\in\mathbb R^5$ packs five $O(1)$ proposal confidence and position scalars: $q_0(v_1)$, $q_0(v_2)$, margin $q_0(v_1)-q_0(v_2)$, $q_0(\mathtt{eos})$, and normalized length $|u|/L_{\max}$, avoiding full-vocabulary $O(V)$ entropy reductions. Using a pre-transposed, zero-initialized table $U\in\mathbb R^{V\times r}$, each shortlist candidate $v_i\in\mathcal S_K(u)$ receives a bounded log-residual
\begin{equation}
\Delta_\phi(v_i,u,x)=\operatorname{clip}(U[v_i]^\top h_u,\,-12,\,12).
\label{eq:residual}
\end{equation}
Training forms globally renormalized $q_\phi(v\mid u,x)=q_0(v\mid u,x)\exp(\Delta_\phi(v,u,x)\,\mathbf{1}\{v\in\mathcal S_K(u)\})/Z_\phi(u)$, with $Z_\phi(u)=\sum_{v'\in\mathcal S_K(u)}q_0(v'\mid u,x)e^{\Delta_\phi(v',u,x)}+1-M_{\mathcal S}(u)$ and $M_{\mathcal S}(u)=\sum_{v'\in\mathcal S_K(u)}q_0(v'\mid u,x)$ ($3.32\text{M}$ params, $0.21\%$ of Whisper; $99.87\%$ in $E,U$; $4{,}128$ in $W_{\rm ctx}$, $+3{,}072$ vs.\ $C=1$).

\begin{table*}[t]
\centering\footnotesize
\caption{25-repeat rotating 3-way WenetSpeech DEV+test benchmark (46,969 utts, 58.26\,h, $B=8, \gamma=8$, shared KV-cache verifier, B200; timing mean$\pm$std over 25 passes; Ours hits $162.0\times$ RTFx). Same-node paired cached-AR speedup ($3.698\times$) is in \S3.2. Stage~2 Pure CTC: $10.566\%$ CER ($192.8\,\text{s}$).}
\label{tab:main_wenet}
\renewcommand{\arraystretch}{0.92}
\setlength{\tabcolsep}{2.6pt}
\begin{tabular}{lcccccccrrr}
\toprule
 & \multicolumn{4}{c}{Acceptance (\%)} & Mean & \multicolumn{2}{c}{Verified CER (\%)} & \multicolumn{1}{c}{Time (s)} & \multicolumn{1}{c}{vs.\ OFF} & \multicolumn{1}{c}{\textbf{vs.\ S1}} \\
\cmidrule(lr){2-5}\cmidrule(lr){7-8}
Configuration ($B=8, \gamma=8$, KV-Cache) & DEV & NET & MEET. & All & Blk & MEET. & All & \multicolumn{1}{c}{(25-rep)} & \multicolumn{1}{c}{(25-rep)} & \multicolumn{1}{c}{\textbf{(25-rep)}} \\
\midrule
Pure CTC Greedy (Official 48k, no verif.) & -- & -- & -- & -- & -- & 13.089 & 10.067 & 197.0 & -- & -- \\
Stage 1: Official 48k (base, KV) & 70.43 & 62.61 & 58.88 & 64.23 & 4.140 & \textbf{9.406} & \textbf{6.718} & 1,410.0$\pm$11.7 & 0.997$\pm$0.001$\times$ & 1.000$\times$ \\
\emph{Stage 2 ($N$-gram OFF, abl., KV)} & 71.31 & 63.53 & 59.23 & 65.00 & 4.188 & 9.656 & 6.803 & 1,405.8$\pm$11.6 & 1.000$\times$ & 1.003$\pm$0.001$\times$ \\
\textbf{Stage 2: Joint $N$-gram (Ours, KV)} & \textbf{78.93} & \textbf{72.46} & \textbf{68.29} & \textbf{73.59} & \textbf{4.788} & 9.662 & 6.805 & \textbf{1,294.9$\pm$10.5} & \textbf{1.086$\pm$0.002$\times$} & \textbf{1.089$\pm$0.002$\times$} \\
\bottomrule
\end{tabular}
\end{table*}

\subsection{Joint Alignment, CUDA Graphs \& Incremental KV-Cache Verifier}
Starting from Stage-1 CTC-Cond, we train with AdamW (seed 777, effective batch 32), updating CTC head ($10^{-4}$), encoder ($10^{-5}$), adapter ($10^{-3}$) and decoder ($10^{-5}$) via warmup, plateau and cosine decay to $0.1\times$ (20k steps on WenetSpeech; 6k target-domain from 4k S1 = 10k total). Combining recognition and target-aligned drafting~\cite{zhou2023distillspec},
\begin{equation}
\mathcal L=\lambda_{\rm ctc}\mathcal L_{\rm ctc}+(1-\lambda_{\rm ctc})\mathcal L_{\rm att}
+\lambda_{\rm tv}(\mathcal L_{\rm tv}+\alpha_{\rm top1}\mathcal L_{\rm top1}).
\label{eq:total_loss}
\end{equation}
At 16 teacher-forced prefix positions $k$ per utterance (15 uniform with replacement + 1 pinned to \texttt{eos} $|y|+1$), let $p_k=\operatorname{sg}(p_\theta(\cdot\mid u_k,x))$, $v_k^*=\arg\max p_k$, $q_k=q_\phi(\cdot\mid u_k,x)$, and $w_k=\mathbf{1}_{\rm fin}(k)(1+3\,\mathbf 1\{\arg\max q_k\ne v_k^*\})$ (masking CTC underflow), defining unnormalized TV ($L_1$) and shortlist top-1 losses:
\begin{equation}
\mathcal L_{\rm tv}=\frac{\sum_k w_k\lVert q_k-p_k\rVert_1}{\sum_k w_k},\enspace
\mathcal L_{\rm top1}=\frac{\sum_k \tilde w_k(-\log q_k(v_k^*))}{\sum_k \tilde w_k},
\label{eq:align_losses}
\end{equation}
where $\tilde w_k=w_k\,\mathbf 1\{v_k^*\in\mathcal S_K(u_k)\land v_k^*\le\mathtt{eos}\}$ ($\mathcal L_{\rm top1}=0$ via $\max(\sum_k\tilde w_k,1)$ if empty), $\lambda_{\rm ctc}=0.3$, $\lambda_{\rm tv}=0.12$ (10\% ramp) and $\alpha_{\rm top1}=0.35$. At inference, we restrict greedy draft selection to $\mathcal S_K(u)$:
\begin{equation}
\hat v=\arg\max_{v_i\in\mathcal S_K(u)}(\log q_0(v_i\mid u,x)+\Delta_\phi(v_i,u,x)),
\label{eq:shortlist_argmax}
\end{equation}
eliminating $O(V)$ scatter while preserving the exact greedy verification rule (no relaxed thresholds); $w_k$ uses full-$V$ $\arg\max q_k$ so $\mathcal L_{\rm tv}$ penalizes mass leakage outside $\mathcal S_K$, while inference runs shortlist-only selection in CUDA Graphs (full-$V$ vs.\ shortlist $\arg\max$ mismatch is $0/64{,}741=0.000\%$ on TEST\_MEETING 2k).

\textbf{Incremental multi-token KV-cache verifier.} To avoid recomputing decoder attention over the full prefix every round, we pre-project cross-attention $K,V$ across all 32 layers once per utterance and maintain an append-only self-attention KV cache with a validity mask for $O(1)$ ragged rollback (on mismatch at $j$, self-KV at positions $\ge j$ is rolled back and $v_j^*$ enters the next round as $u_{\rm last}$, or bonus $v_{\gamma+1}^*$ if all $\gamma$ match): after Round~0 (4-token prompt + $\hat v_{1:\gamma}$), each round forwards only $1+\gamma$ tokens ($[u_{\rm last},\hat v_{1:\gamma}]$) without 4D scatter copies. Models average top-5 DEV checkpoints in FP32 to preserve tied weights.

\section{Experiments}

\subsection{Setup}
All models use Whisper large-v3~\cite{radford2023whisper} in BF16 at $B=8$ on NVIDIA B200 ($\gamma=8$ on WenetSpeech; $\gamma=6$ on adapted AliMeeting/ASCEND). Primary evaluation spans 46,969 WenetSpeech~\cite{zhang2022wenetspeech,wenetwhisperrecipe} DEV+test utts (DEV\_fixed 13,825; TEST\_NET 24,774; TEST\_MEETING 8,370). Adaptation trains on 166.7\,h AliMeeting~\cite{yu2022alimeeting} (185,872 utts) plus $3\times$-upsampled ASCEND~\cite{lovenia2022ascend} (9,869 utts), evaluated on 25,197 dev/test utts. Tables~\ref{tab:main_wenet}--\ref{tab:crossdomain} run 25 rotating passes sharing the KV verifier; paired AR speedups ($T_{\rm AR}/T_{\rm model}$) use same-GPU runs where both cached AR and target verification run on the identical PyTorch SDPA KV-cache path (only the $3.32\text{M}$ shortlist adapter uses CUDA Graphs; Table~\ref{tab:crossdomain} uses $C=4$'s AR). Acc.\ is accepted/proposed draft tokens (stopping at drafted \texttt{eos}, so mean proposed $<\gamma$; excl.\ target bonus/fix), MER scores Chinese chars + English words, RTFx is audio/model time (no I/O), and Mean Blk is accepted text tokens/round (excl.\ \texttt{eos}).

\begin{table*}[t]
\centering\footnotesize
\caption{Step-matched AliMeeting~\cite{yu2022alimeeting} and ASCEND~\cite{lovenia2022ascend} benchmark (25,197 utts, 19.19\,h, $B=8, \gamma=6$, KV; 25 passes, mean$\pm$std; MER/Acc.\ in \%; Ours $102.1\times$ RTFx). Paired \textbf{vs.\ AR}: 5-way run (AR $1{,}793.94\,\text{s}$, Ours $665.67\,\text{s}$). Pure CTC: $24.85\%/24.86\%$ MER ($93.4\,\text{s}$). \texttt{OFF} in Overall uses $C=4$ weights; bottom 3 rows: single-pass 7-way control ($\Delta$ is ON$-$own-\texttt{OFF} Acc.\ in pp; S1\textsubscript{10k} $699.9\,\text{s}$).}
\label{tab:crossdomain}
\renewcommand{\arraystretch}{0.82}
\setlength{\tabcolsep}{3.4pt}
\begin{tabular}{llrrrrrrr}
\toprule
Split (Utts) & Config (10k, $\gamma=6$, KV) & MER & Acc. & Rounds & Time (s) & vs.\ AR & vs.\ OFF & \textbf{vs.\ S1\textsubscript{10k}} \\
\midrule
\texttt{test\_ascend} (1,315) & Stage 1 (no adapter) & 14.77 & 59.43 & 3,776 & 21.5 & 2.797$\times$ & 0.982$\pm$0.002$\times$ & 1.000$\times$ \\
 & Stage 2 ($C=1, r=32$) & 14.86 & 65.49 & 3,450 & 20.3 & 2.945$\times$ & 1.042$\pm$0.007$\times$ & 1.060$\pm$0.006$\times$ \\
 & \textbf{Stage 2 ($C=4$, Ours)} & \textbf{14.35} & \textbf{66.15} & \textbf{3,435} & \textbf{20.2} & \textbf{2.957$\times$} & \textbf{1.046$\pm$0.005$\times$} & \textbf{1.065$\pm$0.005$\times$} \\
\addlinespace[0.6pt]
\texttt{dev\_ascend} (1,130) & Stage 1 (no adapter) & \textbf{16.03} & 58.94 & 3,797 & 20.5 & 3.057$\times$ & 1.019$\pm$0.002$\times$ & 1.000$\times$ \\
 & Stage 2 ($C=1, r=32$) & 16.46 & \textbf{64.69} & \textbf{3,479} & \textbf{19.9} & 3.104$\times$ & \textbf{1.048$\pm$0.006$\times$} & \textbf{1.028$\pm$0.007$\times$} \\
 & \textbf{Stage 2 ($C=4$, Ours)} & 16.33 & 64.00 & 3,529 & 20.0 & \textbf{3.120$\times$} & 1.045$\pm$0.004$\times$ & 1.025$\pm$0.005$\times$ \\
\addlinespace[0.6pt]
\texttt{dev\_alimeeting} (6,442) & Stage 1 (no adapter) & 21.84 & 50.23 & 26,811 & 179.1 & 2.679$\times$ & 0.991$\pm$0.002$\times$ & 1.000$\times$ \\
 & Stage 2 ($C=1, r=32$) & 21.91 & 57.55 & 24,036 & 167.9 & 2.844$\times$ & 1.057$\pm$0.002$\times$ & 1.067$\pm$0.002$\times$ \\
 & \textbf{Stage 2 ($C=4$, Ours)} & \textbf{21.79} & \textbf{57.71} & \textbf{23,721} & \textbf{164.4} & \textbf{2.911$\times$} & \textbf{1.079$\pm$0.002$\times$} & \textbf{1.090$\pm$0.003$\times$} \\
\addlinespace[0.6pt]
\texttt{test\_alimeeting} (16,310) & Stage 1 (no adapter) & \textbf{24.68} & 46.08 & 74,462 & 502.8 & 2.427$\times$ & 1.018$\pm$0.002$\times$ & 1.000$\times$ \\
\emph{(high-noise far-field)} & Stage 2 ($C=1, r=32$) & 24.76 & 53.44 & 66,961 & 474.0 & 2.571$\times$ & 1.080$\pm$0.002$\times$ & 1.061$\pm$0.002$\times$ \\
 & \textbf{Stage 2 ($C=4$, Ours)} & 24.87 & \textbf{53.83} & \textbf{65,869} & \textbf{472.0} & \textbf{2.589$\times$} & \textbf{1.084$\pm$0.002$\times$} & \textbf{1.065$\pm$0.003$\times$} \\
\midrule
\textbf{Overall} (25,197) & Stage 1 (no adapter) & \textbf{23.24} & 48.00 & 108,846 & 723.8 & 2.519$\times$ & 1.010$\pm$0.002$\times$ & 1.000$\times$ \\
 & \emph{Stage 2 ($N$-gram OFF)} & 23.50 & 48.15 & 108,585 & 731.0 & 2.494$\times$ & 1.000$\times$ & 0.990$\pm$0.002$\times$ \\
 & Stage 2 ($C=1, r=32$) & 23.33 & 55.28 & 97,926 & 682.1 & 2.666$\times$ & 1.072$\pm$0.002$\times$ & 1.061$\pm$0.002$\times$ \\
 & \textbf{Stage 2 ($C=4$, Ours)} & 23.35 & \textbf{55.59} & \textbf{96,554} & \textbf{676.5} & \textbf{2.695$\times$} & \textbf{1.081$\pm$0.002$\times$} & \textbf{1.070$\pm$0.003$\times$} \\
\midrule
\textbf{7-way ON/OFF} & $C=0$ ($\psi_u$-only, $\Delta$+0.28) & 23.97 & 48.21 & 110,344 & 764.9 & --- & 0.969$\times$ & 0.915$\times$ \\
\emph{(same-ckpt} & $C=1$ ($r=32$, $\Delta$+6.86) & \textbf{23.33} & 55.28 & 97,926 & 661.7 & --- & 1.064$\times$ & 1.058$\times$ \\
\emph{control, 25,197)} & \textbf{$C=4$ ($r=32$, $\Delta$+7.44)} & 23.35 & \textbf{55.59} & \textbf{96,554} & \textbf{657.4} & --- & \textbf{1.076$\times$} & \textbf{1.065$\times$} \\
\bottomrule
\end{tabular}
\vspace{-2.5pt}
\end{table*}

\subsection{WenetSpeech Main Results \& Timing Repeatability}
Table~\ref{tab:main_wenet} summarizes 25 rotating 3-way timing passes on all 46,969 WenetSpeech utts ($\gamma=8$, mean$\pm$std across timing passes):
\begin{itemize}[leftmargin=*,itemsep=1pt,topsep=1.5pt]
\item \textbf{Three-layer acceleration \& verification parity}: On 2k TEST\_MEETING utts, the shared KV verifier cuts runtime $23.5\%$ ($90.03\to68.88\,\text{s}$, $1.307\times$). On all 46,969 DEV+test utts (paired AR: $4{,}784.44\,\text{s}$, $6.799\%$ CER), the full system takes $1{,}293.97\,\text{s}$ (\textbf{3.698$\times$ vs.\ AR}; $98.49\%$ BF16 parity, $46{,}261/46{,}969$), within $0.07\%$ of the 25-pass mean ($1{,}294.9\,\text{s}$). On full TEST\_MEETING ($8{,}370$ utts), BF16 KV vs.\ AR ($97.35\%$), no-KV vs.\ AR ($97.51\%$), and KV vs.\ no-KV ($97.42\%$) yield $317$ distinct utts with any disagreement; all $317/317$ ($B=8, 1$) and $200/200$ random utts achieve \textbf{100\%} FP32 parity (\texttt{KV\,=\,no-KV\,=\,AR}). Over 25 passes (Table~\ref{tab:main_wenet}), Ours lifts acceptance $+9.36$ pp ($64.23\%\to73.59\%$), cuts rounds $11.2\%$, and hits \textbf{1.089$\pm$0.002$\times$} vs.\ S1 ($162.0\times$ RTFx; $\gamma=6$: $1{,}305.0\,\text{s}$). On held-out \textbf{TEST-only} (33,144 utts), CER is $7.876\%$ (S1), $7.982\%$ (OFF), and $7.986\%$ (Ours, $+0.004$ pp vs.\ OFF) at \textbf{1.092$\pm$0.002$\times$} vs.\ OFF and \textbf{1.094$\pm$0.002$\times$} vs.\ S1.
\item \textbf{Same-checkpoint ablation \& CER gap}: Disabling the adapter on identical Stage-2 weights drops acceptance $-8.59$ pp ($73.59\%\to65.00\%$) and slows decoding to $1{,}405.8\,\text{s}$, giving \textbf{1.086$\pm$0.002$\times$} ($1.098\times$ on TEST\_MEETING; 95\% CI $[1.088\times,1.090\times]$ vs.\ S1, $[1.085\times,1.087\times]$ vs.\ OFF). While $+0.085$ pp CER appears between S1 and S2 OFF ($6.718\%\to6.803\%$), enabling the adapter adds only $+0.002$ pp ($6.805\%$).
\end{itemize}

\subsection{Target-Domain Adaptation (Far-Field \& Code-Switching)}
Table~\ref{tab:crossdomain} evaluates adapted AliMeeting + ASCEND (19.19\,h, $\gamma=6$) over \textbf{25 passes} vs.\ 10k S1, OFF, and $C=1, r=32$ (5-way AR: $1{,}793.94\,\text{s}$, Ours $665.67\,\text{s}$; Pure CTC: $24.85\%/24.86\%$ MER). Over 25,197 utts, Ours hits \textbf{2.695$\times$} vs.\ AR and \textbf{102.1$\times$ RTFx} ($676.5\,\text{s}$), lifting Acc.\ $+7.59$ pp ($48.00\%\to55.59\%$), cutting rounds $11.3\%$, and reaching \textbf{1.070$\pm$0.003$\times$} vs.\ S1 ($[1.069\times,1.071\times]$) and \textbf{1.081$\pm$0.002$\times$} vs.\ OFF ($[1.080\times,1.081\times]$). On \textbf{TEST-only} (17,625 utts), MER is $24.16\%$ (S1), $24.50\%$ (OFF), $24.24\%$ ($C=1$), and $24.32\%$ ($C=4$, $-0.18$ pp vs.\ OFF) at \textbf{1.082$\pm$0.002$\times$} vs.\ OFF and \textbf{1.065$\pm$0.003$\times$} vs.\ S1. Paired 10k bootstrap detects no significant MER shift overall ($+0.11$ pp vs.\ S1, 95\% CI $[-0.34,+0.59]$; $-0.15$ pp vs.\ OFF, $[-0.45,+0.08]$; $+0.02$ pp vs.\ $C=1$, $[-0.39,+0.48]$). In Table~\ref{tab:crossdomain}'s 7-way same-checkpoint \texttt{ON/OFF} control (identical 10k joint training; $C=0$ sets $h_{\rm ctx}=0$ in Eq.~\eqref{eq:ngram_ctx}), enabling reranking improves Acc.\ by $+0.28$ pp ($-45$ rounds, \textbf{0.969$\times$}; TEST-only $+0.29$ pp, $0.969\times$) with $\psi_u$ alone, versus $+6.86$ pp (\textbf{1.064$\times$}) for $C=1$ and $+7.44$ pp (\textbf{1.076$\times$}; $1.008\pm0.001\times$ vs.\ $C=1$ in 25 passes) for $C=4$.

\textbf{Draft-length interaction on \texttt{test\_alimeeting}.} Matching $\gamma=6$ to far-field acceptance ($53.83\%$) lets $C=4$ beat S1 ($1.065\times$), OFF ($1.084\times$), and $C=1$ ($1.004\pm0.001\times$ across 25 passes) even at $\sim$25\% MER; at $\gamma=8$ (Acc.\ $48.43\%$), $C=4$ slowed to $1.026\times$ behind $C=1$ ($1.042\times$), coinciding with longer hypotheses and lower acceptance.

\section{Ablation Studies and Analysis}

\begin{figure}[t]
\centering
\resizebox{0.93\columnwidth}{!}{%
\begin{tikzpicture}[font=\rmfamily]
\draw[black!75, line width=0.45pt] (0.18,2.78) rectangle (3.42,3.10);
\filldraw[fill=cbasefill, draw=cbasestroke, line width=0.55pt] (0.30,2.87) rectangle (0.60,3.01);
\node[right, font=\fontsize{6.6}{7}\selectfont, inner sep=2pt] at (0.62,2.94) {Adapter OFF};
\filldraw[fill=coursfill, draw=coursstroke, line width=0.55pt] (2.26,2.87) rectangle (2.56,3.01);
\node[right, font=\fontsize{6.6}{7}\selectfont, inner sep=2pt] at (2.58,2.94) {Ours};

\draw[black!75, line width=0.45pt] (4.50,2.78) rectangle (8.12,3.10);
\filldraw[fill=ceagerfill, draw=ceagerstroke, line width=0.55pt] (4.60,2.87) rectangle (4.86,3.01);
\node[right, font=\fontsize{6.4}{7}\selectfont, inner sep=1.8pt] at (4.88,2.94) {Eager};
\filldraw[fill=cbasefill, draw=cbasestroke, line width=0.55pt] (5.66,2.87) rectangle (5.92,3.01);
\node[right, font=\fontsize{6.4}{7}\selectfont, inner sep=1.8pt] at (5.94,2.94) {$K$+CG};
\filldraw[fill=coursfill, draw=coursstroke, line width=0.55pt] (6.88,2.87) rectangle (7.14,3.01);
\node[right, font=\fontsize{6.4}{7}\selectfont, inner sep=1.8pt] at (7.16,2.94) {$K$=64*};

\begin{scope}[xshift=0cm]
  \draw[black!80, line width=0.55pt] (0,0) rectangle (3.60,2.62);
  \node[anchor=north west, font=\fontsize{6.6}{7}\selectfont\bfseries] at (0.06, 2.58) {(a) Paired Pos-1 Rescue};
  \foreach \val/\y in {50/0.196, 65/0.783, 80/1.371, 95/1.958}{
    \draw[gray!22, line width=0.3pt] (0,\y) -- (3.60,\y);
    \draw[black!80, line width=0.45pt] (0,\y) -- (-0.06,\y) node[left, font=\fontsize{6.5}{7}\selectfont, inner sep=1.5pt] {\val};
  }
  \node[rotate=90, font=\fontsize{7.0}{7.5}\selectfont] at (-0.54, 1.31) {Pos-1 Acc.\ (\%)};
  \filldraw[fill=cbasefill, draw=cbasestroke, line width=0.55pt] (0.28,0) rectangle (0.63,1.810);
  \filldraw[fill=coursfill, draw=coursstroke, line width=0.55pt] (0.67,0) rectangle (1.02,1.813);
  \node[font=\fontsize{5.8}{6.5}\selectfont, text=black!80, above] at (0.65,1.82) {+0.1};
  \node[font=\fontsize{6.5}{7}\selectfont, align=center, below] at (0.65,-0.04) {Utt.\\[-1pt]Start};

  \filldraw[fill=cbasefill, draw=cbasestroke, line width=0.55pt] (1.43,0) rectangle (1.78,1.841);
  \filldraw[fill=coursfill, draw=coursstroke, line width=0.55pt] (1.82,0) rectangle (2.17,1.935);
  \node[font=\fontsize{5.8}{6.5}\selectfont, text=black!80, above] at (1.80,1.94) {+2.4};
  \node[font=\fontsize{6.5}{7}\selectfont, align=center, below] at (1.80,-0.04) {Post\\[-1pt]Acc.};

  \filldraw[fill=cbasefill, draw=cbasestroke, line width=0.55pt] (2.58,0) rectangle (2.93,0.580);
  \filldraw[fill=coursfill, draw=coursstroke, line width=0.55pt] (2.97,0) rectangle (3.32,1.222);
  \node[font=\fontsize{6.4}{7}\selectfont\bfseries, text=chi, above] at (2.95,1.24) {+16.5\,pp};
  \node[font=\fontsize{6.5}{7}\selectfont, align=center, below] at (2.95,-0.04) {Post\\[-1pt]Corr.};
\end{scope}

\begin{scope}[xshift=4.48cm]
  \draw[black!80, line width=0.55pt] (0,0) rectangle (3.65,2.62);
  \node[anchor=north west, font=\fontsize{6.6}{7}\selectfont\bfseries] at (0.06, 2.58) {(b) Shortlist-$K$ \& CG};
  \foreach \lbl/\y in {1.06/0.379, 1.08/1.137, 1.10/1.895}{
    \draw[gray!22, line width=0.3pt] (0,\y) -- (3.65,\y);
    \draw[black!80, line width=0.45pt] (0,\y) -- (-0.06,\y) node[left, font=\fontsize{6.2}{7}\selectfont, inner sep=1.2pt] {\lbl$\times$};
  }
  \filldraw[fill=ceagerfill, draw=ceagerstroke, line width=0.55pt] (0.18,0) rectangle (0.58,1.099);
  \node[font=\fontsize{5.4}{6}\selectfont, above] at (0.38,1.11) {1.079};
  \node[font=\fontsize{6.2}{7}\selectfont, below] at (0.38,-0.04) {Eag};

  \filldraw[fill=cbasefill, draw=cbasestroke, line width=0.55pt] (0.76,0) rectangle (1.16,1.630);
  \node[font=\fontsize{5.4}{6}\selectfont, above] at (0.96,1.64) {1.093};
  \node[font=\fontsize{6.2}{7}\selectfont, below] at (0.96,-0.04) {16};

  \filldraw[fill=cbasefill, draw=cbasestroke, line width=0.55pt] (1.34,0) rectangle (1.74,1.781);
  \node[font=\fontsize{5.4}{6}\selectfont, above] at (1.54,1.79) {1.097};
  \node[font=\fontsize{6.2}{7}\selectfont, below] at (1.54,-0.04) {32};

  \filldraw[fill=coursfill, draw=coursstroke, line width=0.65pt] (1.92,0) rectangle (2.32,1.819);
  \node[font=\fontsize{5.6}{6}\selectfont\bfseries, text=chi, above] at (2.12,1.83) {1.098};
  \node[font=\fontsize{6.2}{7}\selectfont\bfseries, text=chi, below] at (2.12,-0.04) {64*};

  \filldraw[fill=cbasefill, draw=cbasestroke, line width=0.55pt] (2.50,0) rectangle (2.90,1.819);
  \node[font=\fontsize{5.4}{6}\selectfont, above] at (2.70,1.83) {1.098};
  \node[font=\fontsize{6.2}{7}\selectfont, below] at (2.70,-0.04) {128};

  \filldraw[fill=cbasefill, draw=cbasestroke, line width=0.55pt] (3.08,0) rectangle (3.48,1.668);
  \node[font=\fontsize{5.4}{6}\selectfont, above] at (3.28,1.68) {1.094};
  \node[font=\fontsize{6.2}{7}\selectfont, below] at (3.28,-0.04) {256};

  \node[font=\fontsize{6.6}{7}\selectfont] at (1.85, -0.44) {Shortlist $K$ (Speedup vs.\ OFF)};
  \node[font=\fontsize{5.8}{6.5}\selectfont\bfseries, text=chi, fill=white, draw=coursstroke, rounded corners=1pt, inner sep=1.5pt] at (2.12, 0.34) {CG: 3.0$\times$ kernel};
\end{scope}
\end{tikzpicture}%
}
\vspace{-4pt}
\caption{TEST\_MEETING (2k, $B=8, \gamma=8$, KV, same Stage-2 weights): \textbf{(a)} paired pos-1 rescue along OFF traj.\ ($+16.5$ pp after corrections); \textbf{(b)} shortlist-$K$ \& CG speedup vs.\ OFF ($73.25\,\text{s}$; $K=64$+CG $66.71\,\text{s}$, $113.0\,\mu\text{s}$/call).}
\label{fig:mech_kcg}
\vspace{-4pt}
\end{figure}
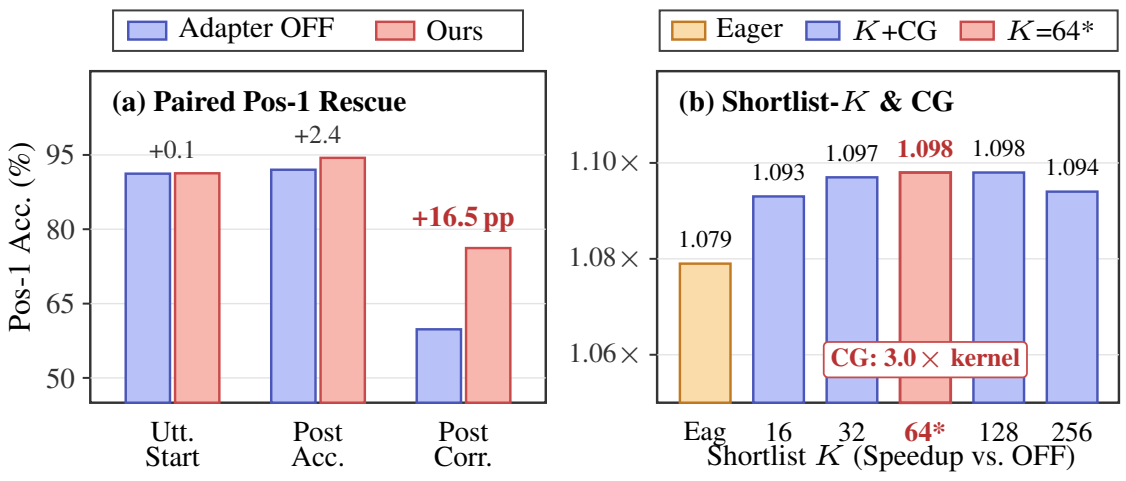

\textbf{Sequential context order.} Pre-KV, adapting only the backbone via 48k TV matching gained $+3.79$ pp acc.\ ($+0.303$ pp CER, $0.985\times$ vs.\ S1); an eager 1-gram head ($r=16, K=256$) hit $72.14\%$ acc.\ yet stalled at $0.993\times$, whereas $K=64$+CG recovered $+9.4\%$. Table~\ref{tab:crossdomain} compares $C=0,1,4$ ($r=32$); WenetSpeech uses $C=4$.

\begin{figure}[t]
\centering
\resizebox{0.93\columnwidth}{!}{%
\begin{tikzpicture}[font=\rmfamily]
\draw[black!75, line width=0.45pt] (1.35,2.56) rectangle (6.75,2.88);
\draw[cbasestroke, densely dashed, line width=1.1pt] (1.50,2.72) -- (1.98,2.72);
\filldraw[fill=cbasefill, draw=cbasestroke, line width=0.55pt] (1.74,2.72) circle (1.6pt);
\node[right, font=\fontsize{6.6}{7}\selectfont, inner sep=2pt] at (2.02,2.72) {Base (S1 / S2 OFF)};
\draw[coursstroke, line width=1.25pt] (4.48,2.72) -- (4.96,2.72);
\filldraw[fill=coursfill, draw=coursstroke, line width=0.55pt] (4.72,2.72) +(-1.5pt,-1.5pt) rectangle +(1.5pt,1.5pt);
\node[right, font=\fontsize{6.6}{7}\selectfont, inner sep=2pt] at (5.00,2.72) {Ours (ON+CG)};

\begin{scope}[xshift=0cm]
  \draw[black!80, line width=0.55pt] (0,0) rectangle (3.60,2.42);
  \node[anchor=north west, font=\fontsize{6.5}{7}\selectfont\bfseries] at (0.06, 2.38) {(a) TEST\_MEETING (2k)};
  \foreach \lbl/\y in {2.6/0.226, 2.9/0.905, 3.2/1.584}{
    \draw[gray!22, line width=0.3pt] (0,\y) -- (3.60,\y);
    \draw[black!80, line width=0.45pt] (0,\y) -- (-0.06,\y) node[left, font=\fontsize{6.2}{7}\selectfont, inner sep=1.2pt] {\lbl$\times$};
  }
  \foreach \g/\x in {4/0.35, 6/1.10, 8/1.85, 10/2.60, 12/3.35}{
    \draw[black!80, line width=0.45pt] (\x,0) -- (\x,-0.06) node[below, font=\fontsize{6.4}{7}\selectfont, inner sep=1.5pt] {\g};
  }
  \node[rotate=90, font=\fontsize{7.0}{7.5}\selectfont] at (-0.76, 1.21) {Speedup vs.\ AR};
  \node[font=\fontsize{6.6}{7}\selectfont] at (1.82, -0.40) {Draft length $\gamma$};

  \fill[coursfill, opacity=0.28] (0.35,1.227) -- (1.10,1.211) -- (1.85,0.998) -- (2.60,0.636) -- (3.35,0.287) -- (3.35,1.120) -- (2.60,1.394) -- (1.85,1.736) -- (1.10,1.822) -- (0.35,1.616) -- cycle;
  \draw[cbasestroke, densely dashed, line width=1.05pt] (0.35,1.227) -- (1.10,1.211) -- (1.85,0.998) -- (2.60,0.636) -- (3.35,0.287);
  \foreach \p in {(0.35,1.227),(1.10,1.211),(1.85,0.998),(2.60,0.636),(3.35,0.287)}{ \filldraw[fill=cbasefill, draw=cbasestroke, line width=0.55pt] \p circle (1.6pt); }
  \draw[coursstroke, line width=1.3pt] (0.35,1.616) -- (1.10,1.822) -- (1.85,1.736) -- (2.60,1.394) -- (3.35,1.120);
  \foreach \p in {(0.35,1.616),(1.10,1.822),(1.85,1.736),(2.60,1.394),(3.35,1.120)}{ \filldraw[fill=coursfill, draw=coursstroke, line width=0.55pt] \p +(-1.5pt,-1.5pt) rectangle +(1.5pt,1.5pt); }

  \node[font=\fontsize{6.0}{6.5}\selectfont\bfseries, text=chi, anchor=south west] at (1.18,1.84) {3.31$\times$};
  \node[font=\fontsize{6.0}{6.5}\selectfont, text=cbasestroke, below] at (0.50,1.18) {3.04$\times$};
  \draw[<->, chi, line width=0.55pt] (3.35,0.34) -- (3.35,1.06);
  \node[font=\fontsize{5.8}{6.4}\selectfont\bfseries, text=chi, fill=white, fill opacity=0.88, text opacity=1, inner sep=0.8pt, anchor=east] at (3.29,0.74) {+14.1\%};
\end{scope}

\begin{scope}[xshift=4.48cm]
  \draw[black!80, line width=0.55pt] (0,0) rectangle (3.60,2.42);
  \node[anchor=north west, font=\fontsize{6.5}{7}\selectfont\bfseries] at (0.06, 2.38) {(b) \texttt{dev\_alimeeting} (1.6k)};
  \foreach \lbl/\y in {2.0/0.358, 2.3/1.075, 2.6/1.792}{
    \draw[gray!22, line width=0.3pt] (0,\y) -- (3.60,\y);
    \draw[black!80, line width=0.45pt] (0,\y) -- (-0.06,\y) node[left, font=\fontsize{6.2}{7}\selectfont, inner sep=1.2pt] {\lbl$\times$};
  }
  \foreach \g/\x in {4/0.35, 6/1.10, 8/1.85, 10/2.60, 12/3.35}{
    \draw[black!80, line width=0.45pt] (\x,0) -- (\x,-0.06) node[below, font=\fontsize{6.4}{7}\selectfont, inner sep=1.5pt] {\g};
  }
  \node[font=\fontsize{6.6}{7}\selectfont] at (1.82, -0.40) {Draft length $\gamma$};

  \fill[coursfill, opacity=0.28] (0.35,1.414) -- (1.10,1.249) -- (1.85,0.941) -- (2.60,0.595) -- (3.35,0.225) -- (3.35,0.583) -- (2.60,0.975) -- (1.85,1.340) -- (1.10,1.813) -- (0.35,1.854) -- cycle;
  \draw[cbasestroke, densely dashed, line width=1.05pt] (0.35,1.414) -- (1.10,1.249) -- (1.85,0.941) -- (2.60,0.595) -- (3.35,0.225);
  \foreach \p in {(0.35,1.414),(1.10,1.249),(1.85,0.941),(2.60,0.595),(3.35,0.225)}{ \filldraw[fill=cbasefill, draw=cbasestroke, line width=0.55pt] \p circle (1.6pt); }
  \draw[coursstroke, line width=1.3pt] (0.35,1.854) -- (1.10,1.813) -- (1.85,1.340) -- (2.60,0.975) -- (3.35,0.583);
  \foreach \p in {(0.35,1.854),(1.10,1.813),(1.85,1.340),(2.60,0.975),(3.35,0.583)}{ \filldraw[fill=coursfill, draw=coursstroke, line width=0.55pt] \p +(-1.5pt,-1.5pt) rectangle +(1.5pt,1.5pt); }

  \node[font=\fontsize{6.0}{6.5}\selectfont\bfseries, text=chi, align=center] (b6) at (2.52,1.62) {Peak wall\\[-1pt]1.099$\times$};
  \draw[->, chi, line width=0.55pt] (b6.north west) -- (1.18,1.80);
\end{scope}
\end{tikzpicture}%
}
\vspace{-4pt}
\caption{Draft-length $\gamma$ sweep ($B=8$, KV): \textbf{(a)} TEST\_MEETING (2k; AR $217.5/217.3\,\text{s}$), shifting peak $\gamma=4\to6$ ($3.305\times$); \textbf{(b)} \texttt{dev\_alimeeting} (1.6k; AR $138.8\,\text{s}$): peak vs.\ AR at $\gamma=4$ ($2.626\times$), peak wall gain vs.\ OFF at $\gamma=6$ ($1.099\times$).}
\label{fig:gamma_sweep}
\vspace{-4pt}
\end{figure}
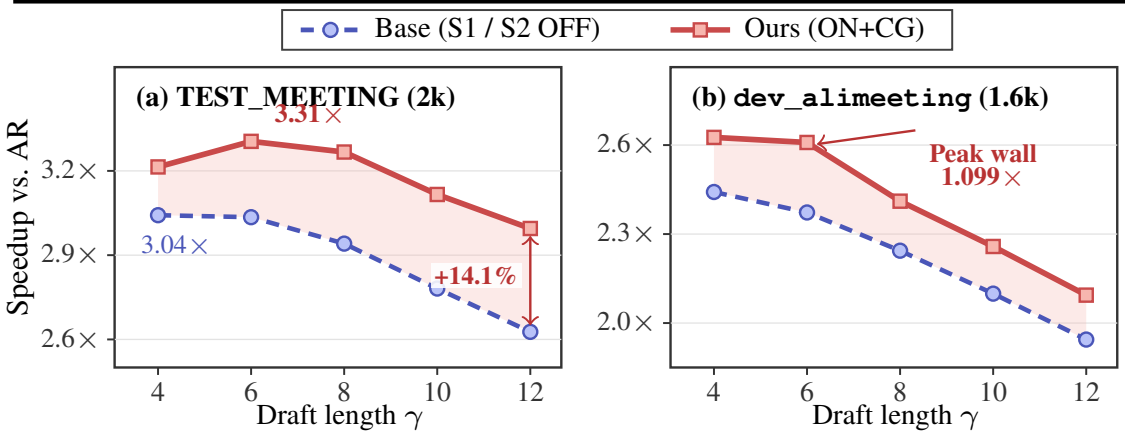

\textbf{Dynamic shortlist, post-correction \& pos-1 mechanism.} Fig.~\ref{fig:mech_kcg}(b) shows CG cuts adapter latency $3.00\times$ ($339.3\to113.0\,\mu\text{s}$/call), with $K=64$+CG giving $1.098\times$ vs.\ OFF ($+1.8\%$ over eager; \texttt{dev\_alimeeting} $1.106\times$). On TEST\_MEETING (2k utts, $\gamma=8$, identical Stage-2 weights): (i) \emph{Shortlist dynamics}: dynamic prefix updates hit $68.78\%$ Acc.\ ($9{,}292$ rounds), whereas precomputing per-position shortlists along un-reranked CTC-Cond drops Acc.\ to $63.61\%$ ($9{,}929$ rounds, losing $56.3\%$ of the $+9.19$ pp gain over OFF's $59.59\%/10{,}496$), and reusing step-1 IDs drops Acc.\ to $27.68\%$ ($17{,}396$ rounds). (ii) \emph{Paired same-prefix audit} (Fig.~\ref{fig:mech_kcg}(a)): testing OFF vs.\ ON on identical round-start prefixes along the OFF (10,496 rounds) and ON (9,292 rounds) trajectories, pos-1 accuracy shifts $+0.10$ pp at utterance start ($91.2\%\to91.3\%$) and $+2.37/+2.35$ pp after full-accepts, but jumps \textbf{$+16.48$ pp} ($59.77\%\to76.25\%$, $948$ fixes vs.\ $83$ regressions) and \textbf{$+20.13$ pp} ($54.60\%\to74.73\%$, $836$ vs.\ $61$) after a target correction ($>90\%$ of net pos-1 fixes). (iii) \emph{Position ablation} (OFF $75.54\,\text{s}$): reranking \emph{only} pos~1 (skipping $j=2\dots8$) hits $65.69\%$ Acc.\ and $68.47\,\text{s}$ (\textbf{1.103$\times$}), retaining \textbf{92.2\%} of full net savings ($67.87\,\text{s}$, \textbf{1.113$\times$}; pos~2--8 only: $62.17\%$, $73.98\,\text{s}$).

\textbf{Full-block acceptance \& $\gamma$.} In Fig.~\ref{fig:gamma_sweep}~\cite{huang2024specdecpp,mamou2024dynamic}, Stage-1 peaks at $\gamma=4$ ($3.042\times$ vs.\ AR; $P(\text{acc}=\gamma)$ drops $56.3\%\to20.3\%$ at $\gamma=12$), while Stage-2 peaks at $\gamma=6$ ($3.305\times$, \textbf{1.086$\times$} best-$\gamma$ gain; $P(\text{acc}=\gamma)$ $40.5\%$ vs.\ $33.2\%$ at $\gamma=8$). On \texttt{dev\_alimeeting}, $\gamma=6$ matches $\gamma=4$ within $0.65\%$ vs.\ AR ($2.609\times$ vs.\ $2.626\times$) with peak wall gain (\textbf{1.099$\times$}), and beats $\gamma=4$ on \texttt{dev\_ascend} ($19.8$ vs.\ $20.5\,\text{s}$); on WenetSpeech, DEV\_fixed ($78.9\%$) and TEST\_NET ($72.5\%$, $82\%$ of utts) favor $\gamma=8$ ($1{,}294.9$ vs.\ $1{,}305.0\,\text{s}$).

\begin{table}[t]
\centering\small
\caption{Full-dataset loss ablation ($B=8$, KV; WS uses a separate 20k controlled ablation suite distinct from Table~\ref{tab:main_wenet}'s main Stage-2 run; S1: $1{,}409.2\,\text{s}$/$6.718\%$ WS, $222.7/494.2\,\text{s}$ adapted).}
\label{tab:loss_ablation}
\footnotesize
\renewcommand{\arraystretch}{0.70}
\setlength{\tabcolsep}{2.2pt}
\begin{tabular}{lrrrrr}
\toprule
Config (KV-Cache) & Err. & Acc. & Rounds & Time (s) & vs.\ S1 \\
\midrule
\multicolumn{6}{l}{\emph{Full WenetSpeech (46,969, 20k, $\gamma=8$; CER)}} \\
Top-1 only (no TV) & 6.794 & 73.12 & 180,579 & 1,301.5 & 1.083$\times$ \\
TV only (no Top-1) & \textbf{6.789} & 73.15 & 180,801 & 1,306.2 & 1.079$\times$ \\
\textbf{TV + Top-1 (Ours)} & 6.840 & \textbf{73.75} & \textbf{179,385} & \textbf{1,297.0} & \textbf{1.086$\times$} \\
\midrule
\multicolumn{6}{l}{\emph{AliMeeting\textsubscript{dev} + ASCEND (8,887, 10k, $\gamma=6$; MER)}} \\
Top-1 only (no TV) & 20.51 & --- & 31,376 & 213.3 & 1.044$\times$ \\
TV only (no Top-1) & \textbf{20.21} & --- & 31,428 & 211.9 & 1.051$\times$ \\
\textbf{TV + Top-1 (Ours)} & 20.32 & --- & \textbf{30,685} & \textbf{206.0} & \textbf{1.081$\times$} \\
\midrule
\multicolumn{6}{l}{\emph{Far-field \texttt{test\_alimeeting} (16,310, 10k, $\gamma=6$; MER)}} \\
Top-1 only (no TV) & 27.30 & 51.55 & 72,297 & 559.3 & 0.884$\times$ \\
TV only (no Top-1) & \textbf{24.33} & 53.38 & 66,131 & \textbf{455.2} & \textbf{1.086$\times$} \\
\textbf{TV + Top-1 (Ours)} & 24.87 & \textbf{53.83} & \textbf{65,869} & 464.1 & 1.065$\times$ \\
\bottomrule
\end{tabular}
\vspace{-5pt}
\end{table}

\textbf{Loss ablation.} In Table~\ref{tab:loss_ablation}, \texttt{TV+Top-1} wins Acc., rounds, and speed on 20k WenetSpeech ($-9.2\,\text{s}$, TEST-only $1.091\times$ vs.\ $1.082\times$, $+0.051$ pp CER) and wins rounds and speed on the 3 moderate splits ($1.081\times$ vs.\ $1.051\times$), motivating our unified default. On far-field \texttt{test\_alimeeting}, dropping $\mathcal L_{\rm tv}$ degrades MER ($27.30\%$, $0.884\times$), while \texttt{TV-only} is faster ($-8.9\,\text{s}$, $-478$ emitted tokens / $-905$ ins.) with lower MER ($24.33\%$ vs.\ $24.87\%$; 25,197-utt overall: $667.1$ vs.\ $670.1\,\text{s}$, $22.95\%$ vs.\ $23.35\%$).

\textbf{Limitations \& English BPE.} Main runs target offline $B=8$ on B200 ($B=1$: $1.046\times$ vs.\ S1, $4.881\times$ vs.\ 10\%-sampled AR) without multi-seed retrains or WenetSpeech $r=32, C=1$; TEST\_MEETING 2k $K$/CG and $\gamma$ sweeps are post-hoc. On English BPE (pre-KV; 6k, 9,217 utts), Stage-2 lifts acc.\ $+2.86$--$+5.34$ pp (Earnings-22 $1.261\times$ vs.\ S1), with no consistent ON+CG vs.\ OFF speedup ($0.973\times$--$1.010\times$).

\vspace{-3.5pt}
\section{Conclusion}
Coupling rolling CTC-Cond top-64 shortlists with a CUDA-Graph token-history reranker ($3.32\text{M}$ params) under a shared KV verifier rescues post-correction pos-1 accuracy ($+16.5$ to $+20.1$ pp on TEST\_MEETING 2k, where pos-1-only retains $92.2\%$ of net savings; adapted $C=0$ yields $+0.28$ pp, $0.969\times$). On held-out test sets ($B=8$), enabling the adapter on identical weights hits \textbf{1.092$\pm$0.002$\times$} ($+0.004$ pp CER; DEV+test \textbf{1.086$\times$}, \textbf{3.698$\times$} vs.\ AR) on WenetSpeech and \textbf{1.082$\pm$0.002$\times$} ($-0.18$ pp MER; DEV+test \textbf{1.081$\times$}, \textbf{2.695$\times$} vs.\ AR) on adapted AliMeeting/ASCEND, with $317/317$ FP32 parity on diverged TEST\_MEETING utts and no consistent speedup on English BPE ($0.973\times$--$1.010\times$).

\clearpage
\section{Generative AI Use Disclosure}
Generative AI tools were used to assist with code refactoring, experiment scripting, and language editing during manuscript preparation. The authors conceived the research, designed the experiments, reviewed and verified all AI-assisted code, scripts, and text, executed all reported runs, and take full responsibility for the content of this paper.

\bibliographystyle{IEEEtran}
\bibliography{references}

\end{document}